\documentclass[10pt,twocolumn]{article}

\usepackage[utf8]{inputenc}
\usepackage[T1]{fontenc}
\usepackage{lmodern}
\usepackage{microtype}
\usepackage[letterpaper,margin=0.75in,columnsep=0.25in]{geometry}
\usepackage{amsmath,amssymb}
\usepackage{booktabs}
\usepackage{multirow}
\usepackage{graphicx}
\usepackage{float}  %
\usepackage{xcolor}
\usepackage[numbers,sort&compress]{natbib}
\usepackage[colorlinks=true,linkcolor=blue!60!black,citecolor=blue!60!black,urlcolor=blue!60!black]{hyperref}

\newcommand{\modelname}{Alambic}  %
\newcommand{\teacher}{Qwen3-Reranker-4B}
\newcommand{\secref}[1]{\hyperref[#1]{Section~\ref*{#1}}}  %
\newcommand{\nemo}{Nemotron-8B}  %

\title{\modelname{}: Open Medical Rerankers}
\newcommand{\affil}[1]{\\{\normalsize #1}}
\renewcommand{\and}{\end{tabular}\hspace{2.2em}\begin{tabular}[t]{c}}
\newcommand{\authorbreak}{\end{tabular}\\[1.1em]\begin{tabular}[t]{c}}
\author{%
  Guillaume Béguec\affil{Gwenlake, France}
  \and Antoine de Parthenay\affil{Gwenlake, France}
  \and Elsa Doyen\affil{Gwenlake, France}
  \authorbreak
  Mathys Rattiname-Delaffon\affil{Gwenlake, France}
  \and Sylvain Barthelemy\affil{Gwenlake, France}\affil{University of Rennes, CREM UMR6211}\affil{Rennes, France}}
\date{}

\begin{document}

\twocolumn[
  \begin{@twocolumnfalse}
    \maketitle
    \begin{abstract}
      Retrieval-augmented generation for clinicians and biomedical researchers stands or falls on reranking, yet the
      best biomedical rerankers are language models of 4 to 8 billion parameters that need a GPU, out of reach for
      hospitals and small teams that must keep patient data on site. We present \modelname{}, three open biomedical
      rerankers of 68\,M, 120\,M and 310\,M parameters that run on a CPU. Each one outperforms every open reranker of
      its size class on four benchmarks of biomedical, clinical and reasoning-intensive retrieval. The 68\,M model
      scores above every open reranker up to 568\,M parameters; the 120\,M model outscores rerankers five to twelve
      times larger (43.6 against 41.5 for Qwen3-Reranker-0.6B on the HAKARI medical leaderboard); and the 310\,M
      model retains 93\,\% of the quality of its 4\,B teacher with thirteen times fewer parameters, and matches it
      on clinical-trial retrieval. The models are distilled from \teacher{} on 257\,k training lists. The gains come from
      synthetic contrastive queries rather than more question-answer pairs, from a tuned training recipe, and from a stronger 8\,B teacher used only on the 35\,\% of queries that require reasoning. We also measure when a second teacher
      helps. Across 903 pairs of open rerankers, the gain of an ensemble is predicted by the performance gap and the
      score correlation of its two members (\(R^2 = 0.80\)--\(0.89\)); for students, the stronger of our two teachers alone is at
      least as good as any combination, and a weak second teacher is harmful. The comparison covers 27 open
      rerankers under one decontaminated protocol. Thanks to early exits, the two larger models are also 22 to 39\,\%
      faster than the Ettin rerankers of their class, and all three stay within 0.03 nDCG@10 of them outside the
      biomedical domain. We release the weights under the Apache 2.0 licence: high-quality biomedical retrieval can
      now run on site, on standard hardware.
    \end{abstract}
    \vspace{1.5em}
  \end{@twocolumnfalse}
]

\section{Introduction}
\label{sec:intro}

\begin{figure*}[t]
  \centering
  \includegraphics[width=0.92\textwidth]{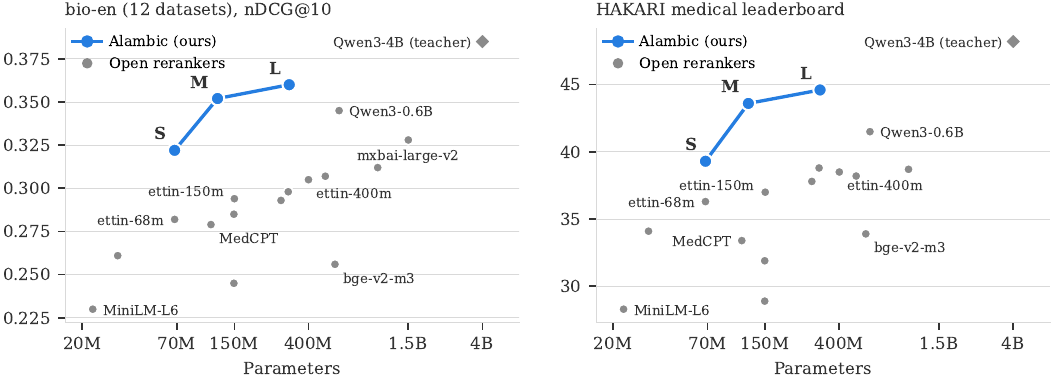}
  \caption{Retrieval quality against model size. Our three models (blue) and the open rerankers of
  Table~\ref{tab:main} (grey), on our 12-dataset biomedical suite (left) and on the public HAKARI medical leaderboard
  (right). Each of our models is above every open reranker of its size, and M is above models up to twelve times
  larger.}
  \label{fig:size}
\end{figure*}

\paragraph{Motivation.}
Retrieval-augmented generation (RAG) systems for clinicians and researchers (literature search, clinical-trial
matching, guideline lookup) depend on the reranking step: the language model reads only the first five to ten
passages, so a wrong order produces a wrong or incomplete answer. The biomedical domain is hard on small general
rerankers. Its vocabulary is specialised and full of synonyms and acronyms, queries are often long (patient
vignettes, eligibility criteria), and many questions require reasoning rather than term matching. On the HAKARI
medical leaderboard, ettin-reranker-68m~\citep{aarsen2026ettinreranker} scores 36.3 against 48.2 for
Qwen3-Reranker-4B~\citep{zhang2025qwen3embedding}, and the reference biomedical cross-encoder,
MedCPT~\citep{jin2023medcpt}, stays below recent general models (33.4).

The strongest rerankers are language models of 4 to 8\,B parameters that need a GPU. A hospital or a small research team needs a model that runs on standard hardware, without a GPU, because
patient data must be processed on site, without external APIs. This calls for open weights under a permissive
licence, small enough for local hardware. Our models are retrieval tools, not clinical decision support.

\paragraph{Our approach.}
We distill \teacher{} into three small cross-encoders, \modelname{}: S (68\,M parameters, from the Ettin-68m
encoder~\citep{weller2025ettin}), M (120\,M) and L (310\,M), both from
BioClinical-ModernBERT~\citep{sounack2025bioclinical} with an early exit. Training lists combine biomedical question-answering data with
synthetic \emph{contrastive} queries, written by an open-weight generator from clusters of similar PubMed abstracts
and clinical trials so that each query separates a document from its near neighbours. A stronger but slower teacher,
Nemotron-3.5-Rerank-8B (\nemo{} below), labels only the queries that require reasoning, and weight
soups~\citep{wortsman2022soups} merge students trained with one and two teachers. Figure~\ref{fig:size} shows the
result.

\paragraph{Contributions.}
\begin{enumerate}
  \item \textbf{Three open biomedical rerankers} (\secref{sec:results}). Each one outperforms every open reranker of
    its size class, by 3.0 to 5.8 points on the HAKARI medical leaderboard, 0.015 to 0.058 nDCG@10 on our
    biomedical suite and 0.016 to 0.046 on the MTEB medical tasks. M (120\,M) outscores Qwen3-Reranker-0.6B and
    mxbai-rerank-large-v2 (1.5\,B); L (310\,M)
    retains 93\,\% of the quality of its 4\,B teacher and matches it on clinical-trial retrieval.
  \item \textbf{A recipe, with its ablations} (\secref{sec:ablations}). Contrastive queries add 0.025 nDCG@10, where
    96\,k more question-answer lists add nothing significant. The size of the student comes next, and early exits give better models that run 22 to 39\,\% faster than the Ettin rerankers of the same class. We also report what did not help.
  \item \textbf{When a second teacher helps} (\secref{sec:teachers}). Across all pairs of 26 open rerankers, an ensemble
    beats its better member only when the two are within about 12\,\% of each other, and a controlled study on 89\,k
    lists shows that a student learns best from the stronger teacher alone, while a weak second teacher hurts.
  \item \textbf{One protocol for all models} (\secref{sec:eval}). 27 open rerankers measured under one protocol:
    decontaminated test sets, identical first stages, confidence intervals, the MTEB medical tasks, speed
    on GPU and CPU, and general-domain retrieval.
\end{enumerate}

\section{Related work}
\label{sec:related}

\paragraph{Rerankers.}
Cross-encoders based on BERT-style encoders~\citep{nogueira2019passage} remain the default second stage. Recent
open families include bge-reranker~\citep{chen2024bgem3}, gte-reranker, jina-reranker-v2, mxbai-rerank and the
Ettin suite~\citep{weller2025ettin}, built on ModernBERT~\citep{warner2024modernbert}. LLM rerankers such as
Qwen3-Reranker~\citep{zhang2025qwen3embedding} and \nemo{}~\citep{nvidia2026nemotron} lead current leaderboards. In the
biomedical domain, MedCPT~\citep{jin2023medcpt} trained a cross-encoder on PubMed search logs.

\paragraph{Distillation for ranking.}
Score distillation from cross-encoders to smaller models~\citep{hofstatter2020marginmse} and listwise distillation
from LLM rerankers~\citep{sun2023rankgpt} are well established. Multi-teacher distillation averages or weights
teacher outputs~\citep{you2017multiteacher}. An ensemble gains over its members to the extent that their errors
differ~\citep{krogh1995ensembles,kuncheva2003diversity}; we measure when this holds for rerankers, and for the
students distilled from them (\secref{sec:teachers}). Early exits were introduced to speed up BERT classifiers and
rankers at inference~\citep{xin2020deebert,xin2020earlyexit}; we use them to improve the full model and to choose
its depth after training.

\paragraph{Synthetic queries.}
InPars~\citep{bonifacio2022inpars} and Promptagator~\citep{dai2023promptagator} generate queries from documents with
LLMs, and GPL~\citep{wang2022gpl} adapts dense retrievers to a new domain with generated queries and cross-encoder
pseudo-labels. We bring this idea to rerankers, with LLM teachers and \emph{contrastive} queries generated from
clusters of similar documents, so that each query separates a positive from its near neighbours.

\paragraph{Biomedical benchmarks.}
BEIR~\citep{thakur2021beir} includes NFCorpus, SciFact and TREC-COVID; R2MED~\citep{li2025r2med} targets
reasoning-intensive medical retrieval; BIRCO~\citep{wang2024birco} and TREC Clinical Trials~\citep{roberts2021trecct}
cover complex objectives and patient-to-trial matching; MTEB~\citep{muennighoff2023mteb,enevoldsen2025mmteb}
groups medical retrieval tasks; HAKARI-Bench~\citep{tateno2026hakari} is a public leaderboard with medical reranking tasks.

\section{Data}
\label{sec:data}

\paragraph{Sources.}
The training set holds about 257\,k lists in four groups (Table~\ref{tab:data}): question answering
(MedMCQA~\citep{pal2022medmcqa}, MedQuAD~\citep{benabacha2019medquad}, PubMedQA~\citep{jin2019pubmedqa} and simulated
PubMed search queries~\citep{hotchpotch2026pubmedsimq}); contrastive queries over PubMed abstracts; queries over ClinicalTrials.gov; and long
reasoning queries over PubMed, Wikipedia and LibreTexts. We excluded every source whose licence restricts training on
its outputs, and no closed model produced any training signal.

\begin{table}[H]
  \centering\small
  \caption{Training sources. \(\approx\): derived from step counts.}
  \label{tab:data}
  \setlength{\tabcolsep}{4pt}
  \begin{tabular}{lrl}
    \toprule
    Source & Lists & Licence \\
    \midrule
    MedMCQA & 35\,000 & Apache-2.0 \\
    MedQuAD & 10\,000 & CC BY 4.0 \\
    PubMedQA & 5\,000 & MIT \\
    Simulated PubMed queries & 10\,000 & CC0 \\
    Contrastive PubMed queries & 59\,749 & Apache-2.0\textsuperscript{\(\dagger\)} \\
    ClinicalTrials.gov queries & \(\approx\)47\,700 & Apache-2.0\textsuperscript{\(\dagger\)} \\
    Reasoning queries, PubMed & \(\approx\)75\,200 & Apache-2.0\textsuperscript{\(\dagger\)} \\
    Reasoning queries, Wikipedia\textsuperscript{\(\ddagger\)} & \(\approx\)14\,000 & CC BY-SA \\
    \midrule
    Total & \(\approx\)257\,000 & \\
    \bottomrule
  \end{tabular}\\[2pt]
  \footnotesize\(\dagger\) generated queries; abstracts and trial records stay under NLM and ClinicalTrials.gov terms.
  \(\ddagger\) and LibreTexts.
\end{table}

\paragraph{Contrastive query generation.}
We build clusters from the PubMed 2026 baseline (28.3\,M records with an abstract) without any model: an anchor
article, two \emph{same-topic} neighbours that share a pair of its major MeSH descriptors, and one
\emph{partial-topic} neighbour that shares only one (same drug, other disease). An open-weight generator
(Qwen3.6-35B-A3B, Apache-2.0~\citep{qwen2026qwen36}) reads the anchor and its neighbours and writes a query that the anchor
answers and the neighbours do not. Queries take six forms: layperson question, claim, keywords, PICO, clinical
vignette and forum post. We weight the forms on which lexical matching fails: BM25 ranks the source first for 95\,\%
of claims but only 36\,\% of forum posts. For clinical trials, half of the 50\,k clusters use a trial alone and half
a trial with its results article, which gives two positives.

\paragraph{Long reasoning queries.}
Clinical cases and detailed forum posts of 120--250 words are generated from a single article with a list of
forbidden words. We keep a query only if BM25 does not rank its source in the top 3, which keeps about 30\,\% of them;
without this filter, BM25 ranks the source first for 70--89\,\% of the queries.

\paragraph{Lists and negatives.}
Candidates are the cluster neighbours, the BM25 top-15 and 10 dense neighbours from bge-m3~\citep{chen2024bgem3}, up
to 28 per list. A negative whose teacher score reaches 95\,\% of the best positive's is masked as a likely false
negative.

\paragraph{Decontamination.}
Before mining, each source goes through a block list built from all evaluation sets: a training passage is removed
when half of its 13-grams appear in a relevant test document, and a training query when it shares an 8-gram with a
test query; one removed passage removes its whole document. Training does not start unless the check finds no relevant test document and no test query. For clinical trials we also remove every cluster that contains a trial
judged in TREC Clinical Trials 2021--2022 or present in BIRCO (36\,537 of 100\,k candidate clusters, before the 50\,k are drawn).
The three MTEB medical tasks outside our suites (PublicHealthQA, ChatDoctor and BRIGHT Biology) pass the same check
against all training sources: none of their 5\,866 queries and none of their 6\,089 relevant documents is contaminated.

\section{Method}
\label{sec:method}

Each student is a cross-encoder built on a ModernBERT encoder.
It learns to reproduce, list by list, the ranking of an LLM teacher, first on general-domain lists and then on the
biomedical lists of \secref{sec:data}. Early exits and weight averaging then give the three released models.

\paragraph{Architecture.}
The student is a cross-encoder~\citep{nogueira2019passage}: the query and one candidate passage form a single
sequence, [CLS] query [SEP] passage [SEP], so that every layer attends across the two texts. The encoders accept up to
8k tokens; we train on sequences of up to 1\,024 tokens, truncating only the passage. The encoder is a ModernBERT~\citep{warner2024modernbert}, a
pre-norm Transformer encoder with rotary position embeddings in which one layer in three attends to the whole
sequence and the others to a local window of 128 tokens, which keeps long inputs cheap. A small head turns the
encoder output into one relevance score: a final layer normalisation, the mean of the token representations, a dense
layer and a linear layer with a single output. The three students share this architecture and the same tokenizer,
and each loads as a standard sequence-classification model.

\paragraph{Base encoders.}
Table~\ref{tab:students} lists the three students. M and L start from BioClinical ModernBERT base and
large~\citep{sounack2025bioclinical}, which continue the pre-training of ModernBERT on 53.5 billion tokens of
biomedical literature and clinical notes. The domain pre-training pays off: on the same 120\,k training lists, the
biomedical base encoder gives a student 0.009 nDCG@10 above the general Ettin encoder of the same size on bio-en
(0.293 against 0.284, \(p = 0.02\)), and 1.4 HAKARI points above the general multilingual encoder mmBERT-base~\citep{marone2025mmbert}
(\secref{sec:ablations}). BioClinical ModernBERT exists in these two sizes only. For S we therefore take the 68\,M
encoder of the Ettin suite~\citep{weller2025ettin}, which follows the ModernBERT architecture and pre-training
recipe at a smaller width. With 68\,M parameters it gives a student as good as mmBERT-small, a multilingual encoder of 141\,M
parameters, trained on the same lists (0.267 against 0.266 on bio-en), and it lets us compare S with
ettin-reranker-68m at equal architecture.

\begin{table}[H]
  \centering\footnotesize
  \caption{The three students. Layers and parameters (in millions): full encoder \(\rightarrow\) delivered model, after the early
  exit. Width: hidden size.}
  \label{tab:students}
  \setlength{\tabcolsep}{2pt}
  \begin{tabular}{@{}llccc@{}}
    \toprule
     & Base encoder & Layers & Width & Params (M) \\
    \midrule
    S & Ettin-68m & 19 & 512 & 68 \\
    M & BioClinical ModernBERT base & 22 \(\rightarrow\) 16 & 768 & 150 \(\rightarrow\) 120 \\
    L & BioClinical ModernBERT large & 28 \(\rightarrow\) 21 & 1\,024 & 395 \(\rightarrow\) 310 \\
    \bottomrule
  \end{tabular}
\end{table}

\paragraph{Teachers.}
Table~\ref{tab:teachers} compares the candidate teachers. \nemo{} is the strongest of these candidates on bio-en and HAKARI, but it is
three times slower than \teacher{} (58 against 18 minutes to score our evaluation suite on one H100), and
Qwen3-Reranker-8B costs twice as much as the 4\,B model for the same quality on bio-en. We therefore label every list
with \teacher{} and add \nemo{} only on the 89\,k reasoning lists (35\,\% of the data), where its lead is largest: 55.2 against
51.1 for \teacher{} on the R2MED group of HAKARI. zerank-2-reranker, a fine-tuned Qwen3-4B under Apache 2.0 since July 2026 (model card, checked on
9 December 2026), that we measured after this choice, reaches 0.404 on bio-en (Table~\ref{tab:all}): a strong candidate teacher for our
next version.

\begin{table}[H]
  \centering\small
  \caption{Teacher candidates: nDCG@10 on bio-en, our 12-dataset suite (\secref{sec:eval}), HAKARI score, and cost
  per pair relative to \teacher{}. HAKARI: published score for \nemo{} and Qwen3-Reranker-0.6B, our harness for the
  others; published scores run 0.9 points above our harness on average (\secref{sec:eval}). z-mean: mean of the
  per-query standardised scores of the two teachers, measured on bio-en only.}
  \label{tab:teachers}
  \setlength{\tabcolsep}{4pt}
  \begin{tabular}{lccc}
    \toprule
    Teacher & bio-en & HAKARI & Cost \\
    \midrule
    Qwen3-Reranker-0.6B & 0.345 & 41.5 & -- \\
    Qwen3-Reranker-4B & 0.384 & 48.2 & 1\(\times\) \\
    Qwen3-Reranker-8B & 0.385 & 49.3 & \(\approx\)2\(\times\) \\
    \nemo{} & 0.400 & 51.5 & 3\(\times\) \\
    \midrule
    4B + 8B (z-mean) & 0.395 & -- & 3\(\times\) \\
    4B + \nemo{} (z-mean) & 0.405 & -- & 4\(\times\) \\
    \bottomrule
  \end{tabular}
\end{table}

\begin{table*}[t]
  \centering\small
  \caption{Main results. nDCG@10 (bio-en, clinical, MTEB medical mean over 17 tasks) and HAKARI leaderboard score.
  Open rerankers grouped by size class (S: under 100\,M parameters, M: 100 to 300\,M, L: above). Bold: best in its
  class. Each of our models is significantly better than every open reranker of its class on bio-en and clinical
  (paired randomisation test, \(p < 0.01\)). The table lists 15 of the 27 rerankers we evaluated; the others score
  lower in their class or have 4\,B parameters or more. --: not measured.}
  \label{tab:main}
  \begin{tabular}{llrcccc}
    \toprule
    Size & Model & Params & bio-en & Clinical & HAKARI & MTEB med. \\
    \midrule
    \multirow{4}{*}{S} & \textbf{\modelname{}-S (ours)} & 68\,M & \textbf{0.322} & \textbf{0.400} & \textbf{39.3} & \textbf{0.361} \\
     & ettin-reranker-68m & 68\,M & 0.282 & 0.353 & 36.3 & 0.336 \\
     & ettin-reranker-32m & 32\,M & 0.261 & 0.356 & 34.1 & 0.318 \\
     & ms-marco-MiniLM-L6-v2 & 23\,M & 0.230 & 0.254 & 28.3 & 0.271 \\
    \midrule
    \multirow{6}{*}{M} & \textbf{\modelname{}-M (ours)} & 120\,M\textsuperscript{\(\ast\)} & \textbf{0.352} & \textbf{0.403} & \textbf{43.6} & \textbf{0.390} \\
     & ettin-reranker-150m & 150\,M & 0.294 & 0.376 & 37.0 & 0.344 \\
     & MedCPT-Cross-Encoder & 110\,M & 0.279 & 0.354 & 33.4 & 0.297 \\
     & granite-reranker-english-r2 & 149\,M & 0.245 & 0.295 & 28.9 & 0.293 \\
     & gte-reranker-modernbert-base & 149\,M & 0.285 & 0.338 & 31.9 & 0.338 \\
     & jina-reranker-v2-base & 278\,M & 0.293 & 0.355 & 37.8 & 0.340 \\
    \midrule
    \multirow{8}{*}{L} & \textbf{\modelname{}-L (ours)} & 310\,M\textsuperscript{\(\ast\)} & \textbf{0.360} & \textbf{0.414} & \textbf{44.6} & \textbf{0.399} \\
     & ettin-reranker-400m & 400\,M & 0.305 & 0.377 & 38.5 & 0.356 \\
     & gte-multilingual-reranker-base & 306\,M & 0.298 & 0.364 & 38.8 & 0.344 \\
     & bge-reranker-v2-m3 & 568\,M & 0.256 & 0.308 & 33.9 & 0.320 \\
     & mxbai-rerank-base-v2 & 0.5\,B & 0.307 & 0.379 & 38.2 & 0.359 \\
     & Qwen3-Reranker-0.6B & 0.6\,B & 0.345 & 0.376 & 41.5 & 0.383 \\
     & ettin-reranker-1b & 1\,B & 0.311 & 0.386 & 38.7 & -- \\
     & mxbai-rerank-large-v2 & 1.5\,B & 0.328 & 0.368 & -- & 0.379 \\
    \midrule
     & Teacher: \teacher{} & 4\,B & 0.384 & 0.407 & 48.2 & 0.429 \\
    \bottomrule
  \end{tabular}\\[2pt]
  \footnotesize\(\ast\) after the early exit (layer 16 of 22, layer 21 of 28); the full encoders have 150\,M and 395\,M parameters.
\end{table*}

\paragraph{Distillation loss.}
For a list of candidates \(d_1,\dots,d_n\) for query \(q\), teacher \(t\) gives scores \(s_t(q,d_i)\), standardised
per query and per teacher into \(z_t(q,d_i)\). In the biomedical stage of the final models, the student
\(f_\theta\) minimises the listwise KL divergence
\begin{equation}
  \mathcal{L} = \mathrm{KL}\big(\mathrm{softmax}(y/\tau)\,\big\|\,\mathrm{softmax}(f_\theta(q,\cdot)/\tau)\big),
  \quad \tau = 1,
\end{equation}
where the target \(y\) depends on the combination rule:
\begin{itemize}
  \item \emph{single teacher}: \(y = z_t\);
  \item \emph{z-score mean} (product of experts): \(y = (z_1 + z_2)/2\);
  \item \emph{mixture}: \(y = \log\frac{1}{2}\big(\mathrm{softmax}(z_1) + \mathrm{softmax}(z_2)\big)\), equivalent to
    summing one KL loss per teacher;
  \item \emph{rank mean}: candidates ordered by mean rank, with the sharpness of the z-score mean.
\end{itemize}
The released models use the single-teacher target on the lists scored by \teacher{} alone and the z-score mean on the
reasoning lists, which both teachers score. \secref{sec:teachers} compares the four rules.

\paragraph{Training.}
Training has two stages. The first is a general-domain stage on 40\,000 English lists labelled by \teacher{}, trained by squared error on
the teacher logit. The
second is one epoch on the biomedical lists: AdamW, learning rate \(10^{-4}\) (\(5 \times 10^{-5}\) for the encoder
of L), weight decay 0.01, linear schedule with 10\,\% warm-up, 20 lists per step, inputs of 1\,024 tokens, bf16. Each
model uses one seed; two seeds of the M recipe differ by 0.003 on bio-en.

\paragraph{Early exits.}
During training, the head also scores the output of two intermediate layers (layers 10 and 14 for S, 11 and 16 for
M, 14 and 21 for L), and the loss at these exits is added to the loss at the last layer. Because the head is shared,
cutting the encoder after layer \(k\) gives an ordinary, shallower model: no parameter is added and inference needs
no special code. The exits serve two purposes. They improve the full model itself (\(+0.013\) nDCG@10 on bio-en for
M), and they let us choose the depth after training. We deliver M at layer 16 of 22 and L at layer 21 of 28, which
score as well as the full model (M: 43.6 HAKARI against 43.4) and leave 120\,M and 310\,M parameters instead of 150\,M and 395\,M
(\secref{sec:efficiency}). S is delivered at full depth.

\paragraph{Weight soups.}
For S and L, the final model averages, with equal weights, a student of our first recipe (\teacher{} only, itself the
average of a pointwise student, trained by squared error on the teacher logit, and a listwise-KL student) and the
two-teacher student (listwise KL, dense negatives, \nemo{} on the reasoning lists). Averaging costs nothing and
balances the two students: S is 0.003 nDCG@10 above its better component on bio-en, and L reaches 44.6 HAKARI against 44.4 for each
component. M is the two-teacher student alone.

\section{Evaluation protocol}
\label{sec:eval}

\begin{itemize}
  \item \textbf{bio-en} (ours): 12 decontaminated datasets, 1\,266 queries: NFCorpus, SciFact, SCIDOCS and TREC-COVID
    in decontaminated versions~\citep{lighton2026decontaminated}, and the eight R2MED tasks~\citep{li2025r2med}. BM25 top-100, inputs of
    1\,024 tokens, macro-average over datasets. We repeat the comparison with a hybrid first stage (BM25 and
    bge-m3~\citep{chen2024bgem3}, reciprocal rank fusion, top-100).
  \item \textbf{Clinical}: TREC Clinical Trials 2021 and 2022~\citep{roberts2021trecct} and BIRCO
    Clinical-Trial~\citep{wang2024birco}, 175 queries, BM25 top-100.
  \item \textbf{HAKARI-med}: the public leaderboard, 13 datasets in three groups (R2MED, medical, clinical trials),
    candidates provided; the score is the mean of the three group means, on a 0--100 scale. For the rerankers listed
    on the leaderboard we report the published score; for the others (our models, the teacher, MedCPT, granite,
    gte-reranker-modernbert, MiniLM and ettin-reranker-1b) we score the same candidates with our harness. On the
    nine listed rerankers of Table~\ref{tab:main}, our harness gives 0.9 points less than the published score on
    average (from 1.5 less to 0.2 more), so this choice does not favour our models.
  \item \textbf{MTEB medical}: the 18 English medical retrieval tasks of MTEB, MTEB BM25 top-100, mteb~2.22.0; the in-domain task
    (MedicalQARetrieval, which overlaps MedQuAD) is reported but excluded from the mean.
  \item \textbf{General domain}: the ten retrieval tasks of MTEB(eng, v2), MTEB BM25 top-100, and the 13 NanoBEIR
    sets, BM25 top-100, against the Ettin rerankers of the same size.
\end{itemize}
Within a suite, all rerankers see the same first-stage candidates. Inputs are truncated to 1\,024 tokens on bio-en
and clinical, and to each model's native length, up to 8\,192 tokens, on HAKARI and MTEB.
We report nDCG@10 with 95\,\% bootstrap confidence intervals over queries~\citep{efron1993bootstrap} and paired
randomisation tests~\citep{smucker2007significance}; Appendix~\ref{app:details} gives the intervals,
the MTEB medical results per task and the scores of all 27 rerankers (Table~\ref{tab:all}). The suites share source datasets (the eight R2MED tasks appear in bio-en, HAKARI
and MTEB medical) and differ in first stage, candidates, input length and harness: each result is thus checked
under several protocols. Differences quoted in the text are computed before rounding.

\section{Results}
\label{sec:results}

Table~\ref{tab:main} and Figure~\ref{fig:size} give the main results.

\paragraph{Against rerankers of the same size.}
Each model leads its size class on every benchmark. Against the best open reranker of its class, S gains 0.040
nDCG@10 on bio-en (\(+14\,\%\)), 0.045 on clinical trials, 3.0 points on HAKARI and 0.024 on the MTEB medical
tasks; M gains 0.058 (\(+20\,\%\)), 0.027, 5.8 points and 0.046; L gains 0.015, 0.028, 3.1 points and 0.016. On bio-en and clinical trials, every one of these differences is significant (\(p < 0.01\)). On HAKARI these
margins use the published scores of the other rerankers; with our harness for every model they reach 4.1, 6.6 and
3.8 points. M is 10 HAKARI points above MedCPT, the reference biomedical cross-encoder.

\paragraph{Against larger rerankers.}
S, with 68\,M parameters, scores above every open reranker up to 568\,M parameters on all four benchmarks,
significantly so on bio-en and clinical trials (\(p < 0.05\)). M, with
120\,M, outscores Qwen3-Reranker-0.6B, five times larger, on all four (43.6 against 41.5 on HAKARI, 0.352 against
0.345 on bio-en, 0.390 against 0.383 on the MTEB medical tasks), and mxbai-rerank-large-v2, twelve times larger
(0.352 against 0.328 on bio-en, 0.390 against 0.379 on MTEB). Its lead is significant on clinical trials against
Qwen3-Reranker-0.6B (0.403 against 0.376, \(p = 0.006\)), and on both bio-en and clinical trials against
mxbai-rerank-large-v2 (\(p < 0.001\)).

These results do not depend on BM25. With a hybrid first stage (BM25 and bge-m3 fused by reciprocal rank fusion),
the order of the models on bio-en is unchanged (Table~\ref{tab:ci}). S, M and L score 0.339, 0.371 and 0.384,
against 0.290, 0.306 and 0.315 for the Ettin rerankers of the same size and 0.412 for the teacher, and their margins
over the best open reranker of each class grow to 0.049, 0.064 and 0.021.

Compared with \teacher{}, L retains 93\,\% of its quality on average over bio-en, HAKARI and the MTEB medical tasks
with thirteen times fewer parameters, M 91\,\% with 33 times fewer, and S 82 to 84\,\% with 59 times fewer. On
clinical-trial retrieval the three models are level with the teacher: L scores 0.414 against 0.407 (difference
\(+0.007\), 95\,\% interval \([-0.008, +0.022]\)), and S and M are within 0.007 of it (\(-0.007\) \([-0.027, +0.013]\)
and \(-0.004\) \([-0.021, +0.013]\)). On nine of the twelve bio-en datasets L is level with its teacher (0.002 below
on average), and it is above it on three of these nine. Most of the remaining difference comes from three reasoning
tasks of R2MED (biology, bioinformatics and medical sciences). On the biology task the general Ettin rerankers also
stay ahead of S and L (0.146 against 0.083 for S, Table~\ref{tab:mteb}); these tasks are the main target of our next
version.

Two MTEB medical tasks, PublicHealthQA and ChatDoctor, are built from questions of the general public, far from our
training queries, which come from the biomedical literature and clinical trials. On these tasks the three models
stay within 0.013 nDCG@10 of the Ettin rerankers of their size, and L is ahead on PublicHealthQA (0.877 against
0.856, Table~\ref{tab:mteb}).

Outside the biomedical domain, the models remain good general rerankers (Table~\ref{tab:general}). They stay within
0.008 to 0.015 nDCG@10 of the Ettin rerankers of the same size on NanoBEIR and within 0.023 to 0.028 on the
retrieval tasks of MTEB(eng, v2), and they are ahead on the scientific sets of these suites (SciFact, SCIDOCS,
NFCorpus, TREC-COVID), by up to 0.14 on NanoSCIDOCS. The difference comes from argument retrieval, duplicate
questions and fact checking (ArguAna, Quora, Climate-FEVER).

\begin{table}[H]
  \centering\small
  \caption{General-domain retrieval, nDCG@10: NanoBEIR (13 sets) and the ten retrieval tasks of MTEB(eng, v2), BM25
  top-100. Ettin: the general reranker of the same size class (68m, 150m, 400m).}
  \label{tab:general}
  \setlength{\tabcolsep}{5pt}
  \begin{tabular}{lcccc}
    \toprule
    & \multicolumn{2}{c}{NanoBEIR} & \multicolumn{2}{c}{MTEB(eng, v2)} \\
    Size & Ours & Ettin & Ours & Ettin \\
    \midrule
    S & 0.680 & 0.695 & 0.540 & 0.569 \\
    M & 0.700 & 0.715 & 0.550 & 0.575 \\
    L & 0.716 & 0.724 & 0.562 & 0.585 \\
    \bottomrule
  \end{tabular}
\end{table}

\section{Ablations}
\label{sec:ablations}

Table~\ref{tab:ablation} follows the M model from a first student trained on human question answering only to the
final model.

The largest data gain comes from the contrastive queries. A student trained on 45\,k human QA lists does not beat
BM25 (0.227 against 0.238). Adding contrastive queries gives \(+0.025\) [\(+0.016\), \(+0.034\)] over a control
without them, whereas 96\,k more QA lists add \(+0.005\) (\(p = 0.14\)). Long reasoning queries add another \(+0.015\)
(0.341 against 0.326, \(p < 0.001\)), mostly on R2MED.

The size of the student comes next. On the same 120\,k lists, a base encoder gains \(+0.027\) over a small one and a
large encoder \(+0.032\) over the base (\(p < 0.001\) each). The biomedical encoder ties mmBERT-base on bio-en, gains
1.4 HAKARI points over it, and is 0.009 above the general Ettin encoder (\(p = 0.02\)).

We tuned the training recipe one setting at a time from the biomedical base encoder (0.293), trained with the
listwise KL and a teacher temperature of 0.5. A pointwise loss (squared error on the teacher logit) adds 0.017, early
exits 0.013 and a learning rate of \(10^{-4}\) 0.009; within the KL, \(\tau = 1\) adds 0.010. The step
\emph{pointwise loss, exits, learning rate} of Table~\ref{tab:ablation} combines the first three, whose gains
overlap: together they add 0.033. With the same exits and learning rate, the KL student at \(\tau = 1\) scores 0.320
against 0.326 for the pointwise one on bio-en, but leads on the clinical-trial group of HAKARI (28.0 against 25.5).
We therefore use both losses: the general-domain stage is pointwise, the v1 model is a soup of a pointwise and a KL
student, and from the dense negatives on, the biomedical stage of M uses the listwise KL at \(\tau = 1\).

The later steps bring smaller gains: the general-domain stage adds 0.9 HAKARI points, dense negatives 0.7, and \nemo{}
on the reasoning lists 0.9 with the same lists (42.7 to 43.6). Inputs of 2\,048 tokens, a second epoch, more human QA
lists and harder generated queries stay within noise, and Wikipedia reasoning queries add 0.2 HAKARI points and
nothing on bio-en.

\begin{table}[H]
  \centering\small
  \caption{From human QA only to the final M model. First block: small general encoder. v1 is a soup of a pointwise
  and a listwise-KL student; the next steps use the listwise KL. ns: not significant.}
  \label{tab:ablation}
  \setlength{\tabcolsep}{4pt}
  \begin{tabular}{lcc}
    \toprule
    Step & bio-en & HAKARI \\
    \midrule
    Human QA only (45\,k lists) & 0.227 & 27.7 \\
    + simulated queries (control) & 0.241 & -- \\
    + contrastive queries (120\,k lists in all) & 0.266 & 33.6 \\
    + 96\,k QA lists (not kept) & 0.271\textsuperscript{ns} & 33.5 \\
    \midrule
    Base encoder & 0.293 & 35.1 \\
    Biomedical base encoder & 0.293 & 36.5 \\
    + pointwise loss, exits, learning rate & 0.326 & 39.3 \\
    + general-domain stage & 0.332 & 40.2 \\
    + reasoning queries, trials (v1) & 0.345 & 41.8 \\
    + dense negatives & 0.348\textsuperscript{ns} & 42.5 \\
    + Wikipedia reasoning & 0.345 & 42.7 \\
    + \nemo{} (final M) & \textbf{0.352} & \textbf{43.6} \\
    \bottomrule
  \end{tabular}
\end{table}

\section{Combining teachers}
\label{sec:teachers}

A student can only be as good as the targets it copies, so the choice of teacher matters as much as the data. Averaging
two rerankers is a cheap way to build a stronger teacher, but it does not always work. This section measures when the
average of two rerankers beats the better of the two (\secref{sec:q1}), then checks whether the answer still holds for
the students trained on them (\secref{sec:study}). The result decided how we use our second teacher.

\subsection{When does averaging two rerankers help?}
\label{sec:q1}

\paragraph{Setup.}
We form every pair among 26 of these rerankers (all but jina-reranker-v2-base): 325 pairs on bio-en, 325 on clinical and 253 on
HAKARI, where 23 of them have per-query scores. For each pair we build an \emph{ensemble}: both rerankers score the
same candidates, the scores of each are standardised per query, and the two are averaged. We then compare the
nDCG@10 of the ensemble with that of the better reranker of the pair. This difference is the \emph{ensemble gain}
\(\Delta\): it is positive when averaging helps and negative when the weaker reranker pulls the stronger one down.

\paragraph{Gap and correlation.}
Two quantities predict the gain. The first is the \emph{performance gap} \(g\): the difference in nDCG@10 between the two rerankers, relative to the
better one (\(g = 10\,\%\) for 0.36 and 0.40). The second is the \emph{correlation} \(\rho\): the Spearman correlation
between their scores on the same candidates, which is high when the two rank documents in the same way and therefore
have little to teach each other. A linear model with these two quantities explains 80 to 89\,\% of the variance of the
gain (Table~\ref{tab:q1}):
\begin{equation}
  \Delta \approx a - b\,g - c\,\rho .
\end{equation}
The constant \(a\) is what two equally good and uncorrelated rerankers would gain; each point of gap removes \(b\), and
correlation removes \(c\). On bio-en, two rerankers of the same quality with the median correlation (\(\rho = 0.46\))
gain \(0.025 - 0.015 \times 0.46 = +0.018\) nDCG@10, and this gain falls to zero when the gap reaches 12\,\% (14\,\% on
clinical and on HAKARI).

\begin{table}[H]
  \centering\small
  \caption{Gain \(\Delta\) of a two-reranker ensemble over its better member, as a function of the performance gap
  \(g\) and the score correlation \(\rho\). Win/loss: number of pairs whose 95\,\% confidence interval is entirely
  above/below zero, for gaps under 3\,\% and above 15\,\%.}
  \label{tab:q1}
  \footnotesize\setlength{\tabcolsep}{3pt}
  \begin{tabular}{lrcccc}
    \toprule
    & & & & \multicolumn{2}{c}{Win/loss} \\
    Bench. & Pairs & Fit \(\Delta \approx\) & \(R^2\) & \(g{<}3\%\) & \(g{>}15\%\) \\
    \midrule
    bio-en & 325 & \(0.025 - 0.16g - 0.015\rho\) & 0.86 & 20/0 & 0/166 \\
    Clinical & 325 & \(0.039 - 0.19g - 0.031\rho\) & 0.80 & 23/0 & 3/114 \\
    HAKARI & 253 & \(0.052 - 0.24g - 0.041\rho\) & 0.89 & 15/0 & 2/127 \\
    \bottomrule
  \end{tabular}
\end{table}

\begin{figure}[H]
  \centering
  \includegraphics[width=\columnwidth]{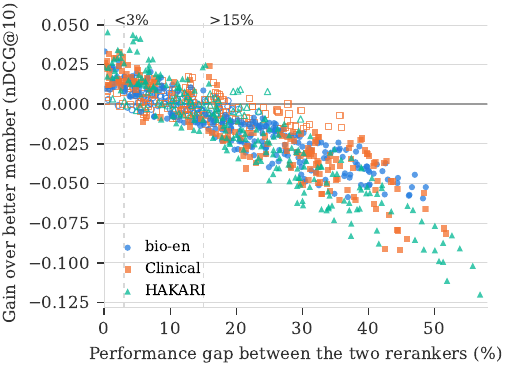}
  \caption{Each point is a pair of rerankers: gain of their ensemble over the better of the two (vertical axis)
  against the performance gap between them (horizontal axis); 903 pairs. Above zero, averaging helps; below, it
  hurts. Filled: 95\,\% confidence interval excludes zero. Dashed lines: gaps of 3\,\% and 15\,\%.}
  \label{fig:q1}
\end{figure}

Figure~\ref{fig:q1} shows the effect of the gap. When the two rerankers are within 3\,\% of each other, the ensemble is better in
all 58 pairs with a significant difference (mean gain \(+0.015\) to \(+0.024\) nDCG@10). When they are more than
15\,\% apart, it is worse in 407 of 412 such pairs (\(-0.025\) to \(-0.036\)): the weaker reranker adds more noise than
information. Between 3 and 15\,\%, the outcome depends on the correlation: at equal gap, the pairs that rank
differently gain more. Over the three benchmarks, 55 of the 64 significant pairs between 5 and 10\,\% gain, and 23 of the
37 between 10 and 15\,\% lose, in line with the 12 to 14\,\% break-even of the fit.

\paragraph{Our teachers.}
On bio-en, \teacher{} and Qwen3-Reranker-8B have the same quality, and their ensemble gains \(+0.010\)
[\(+0.006\), \(+0.014\)]. \teacher{} and \nemo{} are 4\,\% apart and highly correlated (\(\rho = 0.78\)): their
ensemble gains only \(+0.005\) [\(+0.000\), \(+0.010\)] over \nemo{} alone, as the fit predicts (\(+0.007\)). Adding
Qwen3-Reranker-0.6B, 10 to 14\,\% weaker, costs 0.007 to 0.011. On HAKARI, \teacher{} with Qwen3-Reranker-8B gains
\(+0.009\) nDCG@10; \nemo{}'s HAKARI scores are public leaderboard aggregates only, so its pairs cannot be tested
there. In short, two teachers are worth combining only when they are close in quality, and a clearly weaker one
should be left out.

\subsection{What reaches the student?}
\label{sec:study}

The rule of \secref{sec:q1} holds for teachers. To test it on students, we train six M students on the same 89\,k reasoning lists
(fourteen blocks labelled by \teacher{}, \nemo{} and bge-reranker-v2-m3), from the same initialisation and for the same
4\,462 steps; only the target changes (Table~\ref{tab:study}).

\begin{table}[H]
  \centering\small
  \caption{Controlled study: M students trained on the same 89\,k reasoning lists, only the target differs.
  Qwen3-4B: \teacher{}. HAKARI: leaderboard score. \(\ast\): differs from the z-score mean (paired randomisation test, \(p < 0.05\)); Qwen3-4B
  alone also differs on all three.}
  \label{tab:study}
  \begin{tabular}{lccc}
    \toprule
    Target & bio-en & Clinical & HAKARI \\
    \midrule
    Qwen3-4B alone & 0.316 & 0.405 & 37.5 \\
    Nemotron-8B alone & \textbf{0.341}\textsuperscript{\(\ast\)} & 0.415 & \textbf{40.4}\textsuperscript{\(\ast\)} \\
    z-score mean (ref.) & 0.333 & 0.415 & 39.9 \\
    Mixture (two KL) & 0.333 & \textbf{0.417} & 40.0 \\
    Rank mean & 0.333 & \textbf{0.417} & 40.2 \\
    Qwen3-4B + bge (weak) & 0.291\textsuperscript{\(\ast\)} & 0.386\textsuperscript{\(\ast\)} & 35.4\textsuperscript{\(\ast\)} \\
    \bottomrule
  \end{tabular}
\end{table}

For students, the stronger teacher alone is the best choice. On these reasoning lists, where \nemo{} is the stronger teacher, the stronger
teacher alone gives the best student on bio-en (\(+0.008\) nDCG@10 over the z-score mean, \(p = 0.001\)) and on
HAKARI (40.4 against 39.9 leaderboard points; \(+0.008\) nDCG@10 averaged over the 13 datasets, \(p = 0.02\)); on clinical retrieval all combinations
of the two strong teachers tie. How the two teachers are combined does not matter: z-score mean, probability mixture
and rank mean are within 0.002 nDCG@10 of each other (\(p > 0.25\)). A weak second teacher hurts the student badly:
adding bge-reranker-v2-m3 to \teacher{} costs \(0.025\) on bio-en and 2.1 HAKARI points, and falls \(0.042\) below
the z-score mean of the two strong teachers.

Our final models use the z-score mean of the two teachers on the reasoning lists. The study shows that \nemo{} alone
on these lists gives a better student (\(+0.008\) nDCG@10 on bio-en and 0.5 HAKARI points), a gain the next version will take.

As a teacher, the ensemble of \teacher{} and \nemo{} scores 0.405 on bio-en against 0.384 for \teacher{} alone.
For the student, on the full mixture where \nemo{} labels only 35\,\% of the lists, adding it moves M from
0.345 to 0.352 on bio-en (\(p = 0.002\)) and from 42.7 to 43.6 on HAKARI.

\section{Efficiency}
\label{sec:efficiency}

Table~\ref{tab:speed} gives the throughput of our models and of the open rerankers, measured as in the Ettin
release~\citep{aarsen2026ettinreranker}: question-passage pairs from Natural Questions truncated to 512 tokens, best batch
size, median of three passes. S runs at the speed of ettin-reranker-68m, which has the same architecture. The early
exits make M 33\,\% faster than ettin-reranker-150m on the GPU and 39\,\% faster on the CPU, and L 30\,\% and 22\,\%
faster than ettin-reranker-400m. On one GPU, S, M and L rerank 100 candidates in 27, 33 and 62\,ms. On eight CPU threads, S reranks 20
candidates in 0.4\,s, M in 0.8\,s and L in 2.4\,s. The GPU figures of all models use the default attention of
PyTorch, without Flash Attention.

\begin{table}[H]
  \centering\small
  \caption{Throughput in pairs per second, inputs of at most 512 tokens. GPU: one H100, bf16. CPU: eight threads of an
  Intel Xeon Platinum 8468, fp32.}
  \label{tab:speed}
  \setlength{\tabcolsep}{4pt}
  \begin{tabular}{lrrr}
    \toprule
    Model & Params & GPU & CPU \\
    \midrule
    ms-marco-MiniLM-L6-v2 & 23\,M & 5\,485 & 141.1 \\
    \textbf{\modelname{}-S (ours)} & 68\,M & 3\,765 & 44.8 \\
    ettin-reranker-68m & 68\,M & 3\,716 & 39.6 \\
    MedCPT-Cross-Encoder & 110\,M & 4\,893 & 23.1 \\
    \textbf{\modelname{}-M (ours)} & 120\,M & 3\,047 & 24.9 \\
    ettin-reranker-150m & 150\,M & 2\,288 & 17.9 \\
    granite-reranker-english-r2 & 149\,M & 2\,268 & 18.2 \\
    gte-reranker-modernbert-base & 149\,M & 2\,273 & 17.6 \\
    jina-reranker-v2-base & 278\,M & 4\,504 & 24.8 \\
    gte-multilingual-reranker-base & 306\,M & 4\,315 & 16.8 \\
    \textbf{\modelname{}-L (ours)} & 310\,M & 1\,603 & 8.4 \\
    ettin-reranker-400m & 400\,M & 1\,231 & 6.9 \\
    bge-reranker-v2-m3 & 568\,M & 2\,807 & 7.5 \\
    \bottomrule
  \end{tabular}
\end{table}

\paragraph{Quantisation and batching.}
ModernBERT's massive activations break per-tensor int8 quantisation (Spearman correlation with fp32 scores of
0.74--0.85). Block-wise int8 (blocks of 32) keeps a correlation of 0.992--0.997 and the same first candidate in
99\,\% of lists, with files half the size. Sorting candidates by length before batching gives the same scores
2.4 to 2.9 times faster for 100 candidates (Apple M2, four threads).

\section{Limitations}
\label{sec:limitations}

The models are English only, and their training queries are synthetic. We measure retrieval quality, not the answers
of a full RAG system. Each final model uses one seed; two seeds of the M recipe differ by 0.003 on bio-en, well below the margins we
report. Recipe steps, exit depths and soups were chosen on bio-en, HAKARI and the clinical suite; the general-domain
suites and the consumer-health MTEB tasks were run once, on the final models. As for every model we compare with, the pre-training corpora of the base encoders may overlap with test
documents. The models retrieve documents; they do not give medical advice.

\section{Release}
\label{sec:release}

We release the weights of the three models under the Apache 2.0 licence, as \url{https://huggingface.co/gwenlake/alambic-s},
\url{https://huggingface.co/gwenlake/alambic-m} and \url{https://huggingface.co/gwenlake/alambic-l}. All
training and evaluation ran on single preemptible H100 and H200 GPUs.
\nemo{} is released under OpenMDW-1.1, which places no restriction on the use of its outputs; our students
are trained on its scores only and contain none of its weights.

\section{Conclusion}
\label{sec:conclusion}

Small, open and specialised rerankers can deliver most of the quality of LLM rerankers in the biomedical domain.
With 68\,M to 310\,M parameters, the three \modelname{} models lead every open reranker of their size on four
benchmarks, outscore models up to twelve times larger, and reach 93\,\% of the quality of a 4\,B teacher, which they
match on clinical-trial retrieval. They do so on standard hardware: 1\,600 to 3\,800 pairs per second on one GPU, and
a 68\,M model that reranks 20 candidates in less than half a second on a CPU.

The recipe uses open components only: contrastive synthetic queries that
separate a document from its near neighbours, a strong teacher for every list and a stronger one where reasoning is
needed, early exits and weight averaging. Our study of teacher pairs adds a simple rule for anyone who distills
rerankers: on each list, use the best teacher available, and never add a clearly weaker one.

The same study points to the next gains. The stronger teacher alone already gives a better student on the reasoning
lists, and the remaining gap to the teacher is concentrated in reasoning-intensive retrieval, the target of our
next version. The weights are available under the Apache 2.0 licence, so that hospitals, laboratories and small teams can run
high-quality biomedical retrieval on site, on their own hardware.

\appendix

\begin{table*}[t]
  \centering\footnotesize
  \caption{nDCG@10 on the 18 MTEB medical tasks, MTEB BM25 top-100 reranked. Bold: best model below the
  teacher. \(\dagger\): in-domain for our models (overlaps MedQuAD), excluded from the mean. BRIGHT Biology and R2MED Biology are two versions of the same task; dropping either changes no ranking.}
  \label{tab:mteb}
  \setlength{\tabcolsep}{4pt}
  \begin{tabular}{lcccccccccc}
    \toprule
    & & \multicolumn{3}{c}{\modelname{} (ours)} & \multicolumn{5}{c}{Open rerankers} & \\
    \cmidrule(lr){3-5}\cmidrule(lr){6-10}
    Task & BM25 & S & M & L & ettin 68m & ettin 150m & ettin 400m & Qwen3 0.6B & mxbai large & Teacher \\
    \midrule
    NFCorpus & .321 & .364 & .365 & \textbf{.368} & .336 & .341 & .351 & .363 & .344 & .371 \\
    SciFact & .686 & .775 & .780 & .790 & .738 & .738 & .753 & .768 & \textbf{.795} & .791 \\
    TRECCOVID & .623 & .815 & .832 & .822 & .785 & .786 & .805 & \textbf{.881} & .797 & .876 \\
    CUREv1 & .358 & .626 & .647 & \textbf{.667} & .604 & .618 & .631 & .576 & .630 & .660 \\
    PublicHealthQA & .718 & .830 & .843 & .877 & .835 & .842 & .856 & .862 & \textbf{.884} & .897 \\
    R2MED Biology & .080 & .083 & .130 & .125 & .146 & .122 & .135 & \textbf{.150} & .141 & .203 \\
    R2MED Bioinformatics & .212 & .273 & .342 & .341 & .295 & .314 & .290 & \textbf{.388} & .339 & .467 \\
    R2MED Medical-Sciences & .184 & .294 & .384 & \textbf{.387} & .296 & .317 & .342 & .384 & .318 & .461 \\
    R2MED MedXpertQA-Exam & .011 & .019 & .029 & \textbf{.040} & .009 & .016 & .021 & .016 & .025 & .050 \\
    R2MED MedQA-Diag & .017 & .108 & .119 & \textbf{.123} & .086 & .087 & .097 & .090 & .114 & .126 \\
    R2MED PMC-Treatment & .202 & .368 & .420 & \textbf{.445} & .230 & .259 & .281 & .384 & .428 & .431 \\
    R2MED PMC-Clinical & .233 & .373 & .417 & \textbf{.433} & .182 & .207 & .238 & .320 & .327 & .444 \\
    R2MED IIYi-Clinical & .137 & .163 & .207 & \textbf{.229} & .142 & .161 & .168 & .206 & .198 & .242 \\
    BIRCO Clinical-Trial & .103 & \textbf{.223} & .222 & .221 & .181 & .186 & .199 & .218 & .212 & .232 \\
    ChatDoctor & .318 & .540 & .553 & .575 & .553 & .564 & .575 & .550 & \textbf{.575} & .593 \\
    SCIDOCS & .158 & .198 & .204 & \textbf{.213} & .156 & .167 & .178 & .211 & .177 & .251 \\
    BRIGHT Biology & .077 & .080 & .129 & .123 & .144 & .121 & .133 & \textbf{.145} & .137 & .200 \\
    \midrule
    Mean (17 tasks) & .261 & .361 & .390 & \textbf{.399} & .336 & .344 & .356 & .383 & .379 & .429 \\
    \midrule
    MedicalQA\textsuperscript{\(\dagger\)} & .458 & .697 & .699 & .707 & .684 & .693 & .695 & .688 & \textbf{.708} & .722 \\
    \bottomrule
  \end{tabular}
\end{table*}

\section{Detailed results}
\label{app:details}

Table~\ref{tab:ci} gives the confidence intervals of the main results and Table~\ref{tab:mteb} the MTEB
medical results per task.

\begin{table*}[t]
  \centering\footnotesize
  \caption{nDCG@10 with 95\,\% bootstrap confidence intervals over queries (2\,000 resamples, stratified by
  dataset). First stage: BM25 top-100, or a hybrid of BM25 and bge-m3 (reciprocal rank fusion, top-100).}
  \label{tab:ci}
  \setlength{\tabcolsep}{6pt}
  \begin{tabular}{lccc}
    \toprule
    Model & bio-en, BM25 & bio-en, hybrid & Clinical, BM25 \\
    \midrule
    \textbf{\modelname{}-S (ours)} & .322 [.306, .338] & .339 [.322, .355] & .400 [.364, .437] \\
    ettin-reranker-68m & .282 [.267, .296] & .290 [.275, .305] & .353 [.319, .388] \\
    ettin-reranker-32m & .261 [.246, .275] & .266 [.250, .280] & .356 [.322, .387] \\
    ms-marco-MiniLM-L6-v2 & .230 [.216, .244] & .233 [.219, .246] & .254 [.221, .287] \\
    \midrule
    \textbf{\modelname{}-M (ours)} & .352 [.336, .369] & .371 [.354, .388] & .403 [.367, .438] \\
    ettin-reranker-150m & .294 [.278, .309] & .306 [.290, .321] & .376 [.341, .409] \\
    MedCPT-Cross-Encoder & .279 [.264, .293] & .290 [.275, .305] & .354 [.318, .389] \\
    granite-reranker-english-r2 & .245 [.231, .259] & .244 [.230, .258] & .295 [.261, .329] \\
    gte-reranker-modernbert-base & .285 [.270, .301] & .294 [.277, .308] & .338 [.302, .372] \\
    jina-reranker-v2-base & .293 [.276, .307] & .307 [.290, .322] & .355 [.321, .391] \\
    \midrule
    \textbf{\modelname{}-L (ours)} & .360 [.344, .376] & .384 [.367, .400] & .414 [.376, .451] \\
    ettin-reranker-400m & .305 [.289, .320] & .315 [.299, .330] & .377 [.341, .412] \\
    gte-multilingual-reranker-base & .298 [.282, .313] & .309 [.292, .324] & .364 [.327, .398] \\
    bge-reranker-v2-m3 & .256 [.240, .271] & .259 [.243, .274] & .308 [.273, .343] \\
    mxbai-rerank-base-v2 & .307 [.291, .322] & .322 [.305, .338] & .379 [.343, .414] \\
    Qwen3-Reranker-0.6B & .345 [.329, .361] & .363 [.346, .379] & .376 [.340, .412] \\
    ettin-reranker-1b & .311 [.295, .327] & .322 [.305, .337] & .386 [.352, .421] \\
    mxbai-rerank-large-v2 & .328 [.312, .343] & .344 [.327, .359] & .368 [.333, .401] \\
    \midrule
    Teacher: \teacher{} & .384 [.367, .401] & .412 [.395, .429] & .407 [.369, .446] \\
    \bottomrule
  \end{tabular}
\end{table*}

\begin{table}[t]
  \centering\footnotesize
  \caption{All rerankers evaluated, sorted by bio-en: the 27 open rerankers and our three models.
  nDCG@10 on bio-en and clinical (BM25 top-100) and HAKARI score, measured as in
  Table~\ref{tab:main}. --: not measured.}
  \label{tab:all}
  \setlength{\tabcolsep}{2pt}
  \begin{tabular}{@{}lrccc@{}}
    \toprule
    Model & Params & bio-en & Clinical & HAKARI \\
    \midrule
    zerank-2-reranker & 4\,B & .404 & .406 & -- \\
    Nemotron-3.5-Rerank-8B & 8\,B & .400 & .431 & 51.5 \\
    Qwen3-Reranker-8B & 8\,B & .385 & .433 & 49.3 \\
    Qwen3-Reranker-4B (teacher) & 4\,B & .384 & .407 & 48.2 \\
    \textbf{\modelname{}-L (ours)} & 310\,M & \textbf{.360} & \textbf{.414} & \textbf{44.6} \\
    \textbf{\modelname{}-M (ours)} & 120\,M & \textbf{.352} & \textbf{.403} & \textbf{43.6} \\
    Qwen3-Reranker-0.6B & 0.6\,B & .345 & .376 & 41.5 \\
    mxbai-rerank-large-v2 & 1.5\,B & .328 & .368 & -- \\
    \textbf{\modelname{}-S (ours)} & 68\,M & \textbf{.322} & \textbf{.400} & \textbf{39.3} \\
    ettin-reranker-1b & 1\,B & .311 & .386 & 38.7 \\
    mxbai-rerank-base-v2 & 0.5\,B & .307 & .379 & 38.2 \\
    ettin-reranker-400m & 400\,M & .305 & .377 & 38.5 \\
    gte-multilingual-reranker-base & 306\,M & .298 & .364 & 38.8 \\
    ettin-reranker-150m & 150\,M & .294 & .376 & 37.0 \\
    jina-reranker-v2-base & 278\,M & .293 & .355 & 37.8 \\
    gte-reranker-modernbert-base & 149\,M & .285 & .338 & 31.9 \\
    mxbai-rerank-large-v1 & 435\,M & .285 & .293 & 34.0 \\
    ettin-reranker-68m & 68\,M & .282 & .353 & 36.3 \\
    MedCPT-Cross-Encoder & 110\,M & .279 & .354 & 33.4 \\
    mxbai-rerank-base-v1 & 184\,M & .265 & .248 & 32.3 \\
    ettin-reranker-32m & 32\,M & .261 & .356 & 34.1 \\
    bge-reranker-v2-m3 & 568\,M & .256 & .308 & 33.9 \\
    ettin-reranker-17m & 17\,M & .248 & .336 & 32.2 \\
    granite-reranker-english-r2 & 149\,M & .245 & .295 & 28.9 \\
    bge-reranker-large & 560\,M & .242 & .298 & 30.1 \\
    mxbai-rerank-xsmall-v1 & 71\,M & .237 & .261 & 29.5 \\
    ms-marco-MiniLM-L4-v2 & 19\,M & .232 & .244 & 28.1 \\
    ms-marco-MiniLM-L6-v2 & 23\,M & .230 & .254 & 28.3 \\
    bge-reranker-base & 278\,M & .214 & .255 & 27.6 \\
    ms-marco-MiniLM-L12-v2 & 33\,M & .207 & .209 & 26.5 \\
    \bottomrule
  \end{tabular}
\end{table}


\begin{thebibliography}{36}
\providecommand{\natexlab}[1]{#1}
\providecommand{\url}[1]{\texttt{#1}}
\expandafter\ifx\csname urlstyle\endcsname\relax
  \providecommand{\doi}[1]{doi: #1}\else
  \providecommand{\doi}{doi: \begingroup \urlstyle{rm}\Url}\fi

\bibitem[Aarsen(2026)]{aarsen2026ettinreranker}
Tom Aarsen.
\newblock Introducing the {Ettin} reranker family.
\newblock Blog post, \url{https://huggingface.co/blog/ettin-reranker}, 2026.

\bibitem[Ben~Abacha and Demner-Fushman(2019)]{benabacha2019medquad}
Asma Ben~Abacha and Dina Demner-Fushman.
\newblock A question-entailment approach to question answering.
\newblock \emph{BMC Bioinformatics}, 20, 2019.

\bibitem[Bonifacio et~al.(2022)Bonifacio, Abonizio, Fadaee, and
  Nogueira]{bonifacio2022inpars}
Luiz Bonifacio, Hugo Abonizio, Marzieh Fadaee, and Rodrigo Nogueira.
\newblock {InPars}: Data augmentation for information retrieval using large
  language models.
\newblock \emph{arXiv preprint arXiv:2202.05144}, 2022.

\bibitem[Chen et~al.(2024)Chen, Xiao, Zhang, Luo, Lian, and Liu]{chen2024bgem3}
Jianlv Chen, Shitao Xiao, Peitian Zhang, Kun Luo, Defu Lian, and Zheng Liu.
\newblock {BGE} {M3}-embedding: Multi-lingual, multi-functionality,
  multi-granularity text embeddings through self-knowledge distillation.
\newblock \emph{arXiv preprint arXiv:2402.03216}, 2024.

\bibitem[Dai et~al.(2023)Dai, Zhao, Ma, Luan, Ni, Lu, Bakalov, Guu, Hall, and
  Chang]{dai2023promptagator}
Zhuyun Dai, Vincent~Y. Zhao, Ji~Ma, Yi~Luan, Jianmo Ni, Jing Lu, Anton Bakalov,
  Kelvin Guu, Keith~B. Hall, and Ming-Wei Chang.
\newblock Promptagator: Few-shot dense retrieval from 8 examples.
\newblock In \emph{Proceedings of ICLR}, 2023.

\bibitem[Efron and Tibshirani(1993)]{efron1993bootstrap}
Bradley Efron and Robert~J. Tibshirani.
\newblock \emph{An Introduction to the Bootstrap}.
\newblock Chapman \& Hall, 1993.

\bibitem[Enevoldsen et~al.(2025)]{enevoldsen2025mmteb}
Kenneth Enevoldsen et~al.
\newblock {MMTEB}: Massive multilingual text embedding benchmark.
\newblock In \emph{Proceedings of ICLR}, 2025.

\bibitem[Hofst{\"a}tter et~al.(2020)Hofst{\"a}tter, Althammer, Schr{\"o}der,
  Sertkan, and Hanbury]{hofstatter2020marginmse}
Sebastian Hofst{\"a}tter, Sophia Althammer, Michael Schr{\"o}der, Mete Sertkan,
  and Allan Hanbury.
\newblock Improving efficient neural ranking models with cross-architecture
  knowledge distillation.
\newblock \emph{arXiv preprint arXiv:2010.02666}, 2020.

\bibitem[{hotchpotch}(2026)]{hotchpotch2026pubmedsimq}
{hotchpotch}.
\newblock {PubMed} abstract {IR} simulated search queries.
\newblock Dataset,
  \url{https://huggingface.co/datasets/hotchpotch/pubmed-abstract-ir-simulated-search-queries},
  2026.

\bibitem[Jin et~al.(2019)Jin, Dhingra, Liu, Cohen, and Lu]{jin2019pubmedqa}
Qiao Jin, Bhuwan Dhingra, Zhengping Liu, William Cohen, and Xinghua Lu.
\newblock {PubMedQA}: A dataset for biomedical research question answering.
\newblock In \emph{Proceedings of EMNLP-IJCNLP}, 2019.

\bibitem[Jin et~al.(2023)Jin, Kim, Chen, Comeau, Yeganova, Wilbur, and
  Lu]{jin2023medcpt}
Qiao Jin, Won Kim, Qingyu Chen, Donald~C. Comeau, Lana Yeganova, W.~John
  Wilbur, and Zhiyong Lu.
\newblock Medcpt: Contrastive pre-trained transformers with large-scale pubmed
  search logs for zero-shot biomedical information retrieval.
\newblock \emph{Bioinformatics}, 39\penalty0 (11), 2023.

\bibitem[Krogh and Vedelsby(1995)]{krogh1995ensembles}
Anders Krogh and Jesper Vedelsby.
\newblock Neural network ensembles, cross validation, and active learning.
\newblock In \emph{Advances in Neural Information Processing Systems},
  volume~7, 1995.

\bibitem[Kuncheva and Whitaker(2003)]{kuncheva2003diversity}
Ludmila~I. Kuncheva and Christopher~J. Whitaker.
\newblock Measures of diversity in classifier ensembles and their relationship
  with the ensemble accuracy.
\newblock \emph{Machine Learning}, 51\penalty0 (2):\penalty0 181--207, 2003.

\bibitem[{LightOn}(2026)]{lighton2026decontaminated}
{LightOn}.
\newblock Decontaminated {BEIR} datasets ({NFCorpus}, {SciFact}, {SCIDOCS},
  {TREC-COVID}).
\newblock Datasets, \url{https://huggingface.co/lightonai}, 2026.

\bibitem[Marone et~al.(2025)Marone, Weller, Fleshman, Yang, Lawrie, and
  Van~Durme]{marone2025mmbert}
Marc Marone, Orion Weller, William Fleshman, Eugene Yang, Dawn Lawrie, and
  Benjamin Van~Durme.
\newblock {mmBERT}: A modern multilingual encoder with annealed language
  learning.
\newblock \emph{arXiv preprint arXiv:2509.06888}, 2025.

\bibitem[Muennighoff et~al.(2023)Muennighoff, Tazi, Magne, and
  Reimers]{muennighoff2023mteb}
Niklas Muennighoff, Nouamane Tazi, Lo{\"i}c Magne, and Nils Reimers.
\newblock {MTEB}: Massive text embedding benchmark.
\newblock In \emph{Proceedings of EACL}, 2023.

\bibitem[Nogueira and Cho(2019)]{nogueira2019passage}
Rodrigo Nogueira and Kyunghyun Cho.
\newblock Passage re-ranking with {BERT}.
\newblock \emph{arXiv preprint arXiv:1901.04085}, 2019.

\bibitem[{NVIDIA}(2026)]{nvidia2026nemotron}
{NVIDIA}.
\newblock {Nemotron-3.5-Rerank-8B}.
\newblock Model card,
  \url{https://huggingface.co/nvidia/Nemotron-3.5-Rerank-8B-BF16}, 2026.

\bibitem[Pal et~al.(2022)Pal, Umapathi, and Sankarasubbu]{pal2022medmcqa}
Ankit Pal, Logesh~Kumar Umapathi, and Malaikannan Sankarasubbu.
\newblock {MedMCQA}: A large-scale multi-subject multi-choice dataset for
  medical domain question answering.
\newblock In \emph{Proceedings of the Conference on Health, Inference, and
  Learning (CHIL)}, 2022.

\bibitem[{Qwen Team}(2026)]{qwen2026qwen36}
{Qwen Team}.
\newblock {Qwen3.6-35B-A3B}.
\newblock Model card, \url{https://huggingface.co/Qwen/Qwen3.6-35B-A3B}, 2026.

\bibitem[Roberts et~al.(2021)Roberts, Demner-Fushman, Voorhees, Bedrick, and
  Hersh]{roberts2021trecct}
Kirk Roberts, Dina Demner-Fushman, Ellen~M. Voorhees, Steven Bedrick, and
  William~R. Hersh.
\newblock Overview of the {TREC} 2021 clinical trials track.
\newblock In \emph{Proceedings of the Thirtieth Text REtrieval Conference (TREC
  2021)}, 2021.

\bibitem[Smucker et~al.(2007)Smucker, Allan, and
  Carterette]{smucker2007significance}
Mark~D. Smucker, James Allan, and Ben Carterette.
\newblock A comparison of statistical significance tests for information
  retrieval evaluation.
\newblock In \emph{Proceedings of the 16th ACM Conference on Information and
  Knowledge Management (CIKM)}, pages 623--632, 2007.

\bibitem[Sounack et~al.(2025)Sounack, Davis, Durieux, Chaffin, Pollard, Lehman,
  Johnson, McDermott, Naumann, and Lindvall]{sounack2025bioclinical}
Thomas Sounack, Joshua Davis, Brigitte Durieux, Antoine Chaffin, Tom~J.
  Pollard, Eric Lehman, Alistair E.~W. Johnson, Matthew McDermott, Tristan
  Naumann, and Charlotta Lindvall.
\newblock Bioclinical modernbert: A state-of-the-art long-context encoder for
  biomedical and clinical nlp.
\newblock \emph{arXiv preprint arXiv:2506.10896}, 2025.

\bibitem[Sun et~al.(2023)Sun, Yan, Ma, Wang, Ren, Chen, Yin, and
  Ren]{sun2023rankgpt}
Weiwei Sun, Lingyong Yan, Xinyu Ma, Shuaiqiang Wang, Pengjie Ren, Zhumin Chen,
  Dawei Yin, and Zhaochun Ren.
\newblock Is {ChatGPT} good at search? investigating large language models as
  re-ranking agents.
\newblock In \emph{Proceedings of EMNLP}, 2023.

\bibitem[Tateno(2026)]{tateno2026hakari}
Yuichi Tateno.
\newblock {HAKARI-Bench}: A lightweight benchmark for comparing retrieval
  architectures and efficiency settings under unified conditions.
\newblock \emph{arXiv preprint arXiv:2606.22778}, 2026.

\bibitem[Thakur et~al.(2021)Thakur, Reimers, R{\"u}ckl{\'e}, Srivastava, and
  Gurevych]{thakur2021beir}
Nandan Thakur, Nils Reimers, Andreas R{\"u}ckl{\'e}, Abhishek Srivastava, and
  Iryna Gurevych.
\newblock {BEIR}: A heterogeneous benchmark for zero-shot evaluation of
  information retrieval models.
\newblock In \emph{NeurIPS Datasets and Benchmarks Track}, 2021.

\bibitem[Wang et~al.(2022)Wang, Thakur, Reimers, and Gurevych]{wang2022gpl}
Kexin Wang, Nandan Thakur, Nils Reimers, and Iryna Gurevych.
\newblock {GPL}: Generative pseudo labeling for unsupervised domain adaptation
  of dense retrieval.
\newblock In \emph{Proceedings of NAACL}, 2022.

\bibitem[Wang et~al.(2024)Wang, Wang, Cao, Wang, Paturi, and
  Bergen]{wang2024birco}
Xiaoyue Wang, Jianyou Wang, Weili Cao, Kaicheng Wang, Ramamohan Paturi, and
  Leon Bergen.
\newblock {BIRCO}: A benchmark of information retrieval tasks with complex
  objectives.
\newblock \emph{arXiv preprint arXiv:2402.14151}, 2024.

\bibitem[Warner et~al.(2024)Warner, Chaffin, Clavi{\'e}, Weller, Hallstr{\"o}m,
  Taghadouini, Gallagher, Biswas, Ladhak, Aarsen, Cooper, Adams, Howard, and
  Poli]{warner2024modernbert}
Benjamin Warner, Antoine Chaffin, Benjamin Clavi{\'e}, Orion Weller, Oskar
  Hallstr{\"o}m, Said Taghadouini, Alexis Gallagher, Raja Biswas, Faisal
  Ladhak, Tom Aarsen, Nathan Cooper, Griffin Adams, Jeremy Howard, and Iacopo
  Poli.
\newblock Smarter, better, faster, longer: A modern bidirectional encoder for
  fast, memory efficient, and long context finetuning and inference.
\newblock \emph{arXiv preprint arXiv:2412.13663}, 2024.

\bibitem[Weller et~al.(2025)Weller, Ricci, Marone, Chaffin, Lawrie, and
  Van~Durme]{weller2025ettin}
Orion Weller, Kathryn Ricci, Marc Marone, Antoine Chaffin, Dawn Lawrie, and
  Benjamin Van~Durme.
\newblock Seq vs seq: An open suite of paired encoders and decoders.
\newblock \emph{arXiv preprint arXiv:2507.11412}, 2025.

\bibitem[Wortsman et~al.(2022)Wortsman, Ilharco, Gadre, Roelofs, Gontijo-Lopes,
  Morcos, Namkoong, Farhadi, Carmon, Kornblith, and Schmidt]{wortsman2022soups}
Mitchell Wortsman, Gabriel Ilharco, Samir~Yitzhak Gadre, Rebecca Roelofs,
  Raphael Gontijo-Lopes, Ari~S. Morcos, Hongseok Namkoong, Ali Farhadi, Yair
  Carmon, Simon Kornblith, and Ludwig Schmidt.
\newblock Model soups: Averaging weights of multiple fine-tuned models improves
  accuracy without increasing inference time.
\newblock In \emph{Proceedings of ICML}, 2022.

\bibitem[Xin et~al.(2020{\natexlab{a}})Xin, Nogueira, Yu, and
  Lin]{xin2020earlyexit}
Ji~Xin, Rodrigo Nogueira, Yaoliang Yu, and Jimmy Lin.
\newblock Early exiting {BERT} for efficient document ranking.
\newblock In \emph{Proceedings of SustaiNLP}, 2020{\natexlab{a}}.

\bibitem[Xin et~al.(2020{\natexlab{b}})Xin, Tang, Lee, Yu, and
  Lin]{xin2020deebert}
Ji~Xin, Raphael Tang, Jaejun Lee, Yaoliang Yu, and Jimmy Lin.
\newblock {DeeBERT}: Dynamic early exiting for accelerating {BERT} inference.
\newblock In \emph{Proceedings of ACL}, 2020{\natexlab{b}}.

\bibitem[You et~al.(2017)You, Xu, Xu, and Tao]{you2017multiteacher}
Shan You, Chang Xu, Chao Xu, and Dacheng Tao.
\newblock Learning from multiple teacher networks.
\newblock In \emph{Proceedings of KDD}, 2017.

\bibitem[Zhang et~al.(2025{\natexlab{a}})Zhang, Li, Zhou, and Liu]{li2025r2med}
Xiangxu Zhang, Lei Li, Xiao Zhou, and Zheng Liu.
\newblock {R2MED}: A benchmark for reasoning-driven medical retrieval.
\newblock \emph{arXiv preprint arXiv:2505.14558}, 2025{\natexlab{a}}.

\bibitem[Zhang et~al.(2025{\natexlab{b}})Zhang, Li, Long, Zhang, Lin, Yang,
  Xie, Yang, Liu, Lin, Huang, and Zhou]{zhang2025qwen3embedding}
Yanzhao Zhang, Mingxin Li, Dingkun Long, Xin Zhang, Huan Lin, Baosong Yang,
  Pengjun Xie, An~Yang, Dayiheng Liu, Junyang Lin, Fei Huang, and Jingren Zhou.
\newblock Qwen3 embedding: Advancing text embedding and reranking through
  foundation models.
\newblock \emph{arXiv preprint arXiv:2506.05176}, 2025{\natexlab{b}}.

\end{thebibliography}
\end{document}